\documentclass{ifacconf}

\usepackage{graphicx}      
\usepackage{natbib}        
\usepackage{tikz}
\usetikzlibrary{decorations.pathmorphing}
\usepackage{amsmath,amssymb,mathtools}
\usepackage{bm}
\usepackage{enumitem}

\usepackage{comment}

\newcommand{\R}{\mathbb{R}}
\newcommand{\E}{\mathbb{E}}

\newcommand{\tr}{\operatorname{tr}}
\newcommand{\sym}{\operatorname{sym}}

\newcommand{\skw}{\operatorname{skew}}
\newcommand{\diag}{\operatorname{diag}}
\newcommand{\Astar}{A_\star}

\newcommand{\Ath}{A_\theta}
\newcommand{\norm}[1]{\left\lVert #1 \right\rVert}
\newcommand{\inner}[1]{\left\langle #1 \right\rangle}
\providecommand{\half}{\tfrac{1}{2}}
\renewcommand{\half}{\tfrac{1}{2}}

\usepackage[normalem]{ulem}

\begin{document}
\begin{frontmatter}

\title{Spectral Bias in Linear Port-Hamiltonian System Identification\thanksref{footnoteinfo}} 

\thanks[footnoteinfo]{This work has been supported by the EIPHI Graduate School (contract ANR-17-EURE-0002) and Bourgogne-Franche-Comt\'e Region.}

\author[First]{Achraf El Messaoudi} 
\author[First]{Karim Cherifi} 
\author[First]{Yann Le Gorrec}
\author[First]{Yongxin Wu}

\address[First]{Universit\'e Marie et Louis Pasteur, SUPMICROTECH, CNRS, institut FEMTO-ST, F-25000 Besan\c{c}on, France.}

\begin{abstract}                
Spectral bias commonly refers to the tendency of neural networks to learn low-frequency components before high-frequency ones. In this paper, we study the analogous question in linear system identification from state data, where the relevant spectral components are the modes of the system. For an unstructured model trained by gradient flow, the learning speeds are determined by the eigenvalues of the state covariance. By relating this covariance to the system dynamics, we show that the order in which the system modes are learned depends mainly on modal damping. We find that the port-Hamiltonian (pH) parametrization makes the learning times of the modes more uniform, which reduces the spectral bias. These results are illustrated with a mass-spring–damper chain and an
RLC ladder.
\end{abstract}

\begin{keyword}
System identification, linear systems, Port-Hamiltonian systems, Spectral bias.
\end{keyword}

\end{frontmatter}

\section{Introduction}

Neural networks trained by gradient descent do not learn all the frequencies of a target function at the same speed. They first learn the low-frequency part, and they need many more iterations to learn the high-frequency part. This effect is called spectral bias \citep{rahaman2019,xu2020,basri2019}. Spectral bias is also important for dynamical systems, since a system with several modes can contain components with very different frequencies, and the fast ones may be learned late or not learned at all.


Port-Hamiltonian (pH) formulations have gained interest for learning nonlinear dynamical systems. A pH system separates the part of a physical system that conserves energy from the part that dissipates it. PH identification architectures \citep{desai2021,cherifi2025,elmessaoudi2026phkan} impose this separation as a hard constraint, so that the learned model respects the energy balance by construction. However, to our knowledge, how this hard constraint influences spectral bias has not been studied.


In this work, we consider the case where a linear model is used to approximate linear pH dynamics and is trained using gradient descent. The main contribution is an exact characterization of the parameter updates, which allows us to explicitly analyze how the pH structure influences the learning speed of each mode compared with conventional unstructured linear system identification \citep{ljung1999}. This analysis provides theoretical insights into the role of physical structure in learning dynamics and constitutes a first step toward understanding how the pH structure affects the training of nonlinear models based on deep neural networks using gradient descent.
 
The paper is organized as follows. Section~\ref{sec:setting} formulates the problem. Sections~\ref{sec:free} and~\ref{sec:cov} analyze the learning rates of individual modes in unstructured linear models and their dependence on the system dynamics.  Sections~\ref{sec:ph} and~\ref{sec:phspeeds} introduce the pH structure and investigate its influence on the learning rates. Finally, Section~\ref{sec:num} presents numerical examples to illustrate and validate the theoretical results.

\paragraph*{Notation} The space of real $d\times d$ matrices denoted by $\R^{d\times d}$, with the Frobenius inner product and norm
\begin{equation}\label{eq:frob}
\inner{X,Y}=\tr(X^\top Y)=\sum_{i,j}X_{ij}Y_{ij},\quad \norm{X}_F^2=\inner{X,X}.
\end{equation}
A matrix $S$ is symmetric if $S^\top=S$ and skew-symmetric if $S^\top=-S$. Every square matrix $M$ is the sum of a symmetric and a skew-symmetric part,
\begin{equation}\label{eq:proj}
\begin{gathered}
M=\sym(M)+\skw(M),\\
\sym(M)=\half(M+M^\top),\quad\skw(M)=\half(M-M^\top).
\end{gathered}
\end{equation}
The two parts are orthogonal for (\ref{eq:frob}). Indeed, if $S$ is symmetric and $K$ is skew-symmetric, then $\inner{S,K}=\tr(SK)=\tr((SK)^\top)=-\tr(KS)=-\inner{S,K}$, so $\inner{S,K}=0$. We write $S\succeq0$ (resp.\ $S\succ0$) when $S$ is symmetric positive semidefinite (resp. positive definite). The matrix $\diag(p_1,\dots,p_d)$ is diagonal with entries $p_i$, and $\E$ denotes the expectation.

\section{Problem setting}
\label{sec:setting}

Consider the problem of identifying a system from data, assuming that the underlying system dynamics admit a linear representation.

\begin{assum}\label{ass:true}
There exists a matrix $\Astar\in\R^{d\times d}$ such that the state $x(t)\in\R^d$ obeys
\begin{equation}\label{eq:true}
\dot x=\Astar x .
\end{equation}
\end{assum}

We observe $N$ pairs $(x_k,\dot x_k)$ with $\dot x_k=\Astar x_k$ and $k=1,\dots,N$. We look for a model $\dot{\widehat x}=\Ath x$, where $\Ath\in\R^{d\times d}$ is for the moment a free matrix. The model is trained on the mean squared error between predicted and observed state derivatives,
\begin{equation}\label{eq:loss}
L(\Ath)=\frac1{2N}\sum_{k=1}^N\norm{\Ath x_k-\dot x_k}^2 .
\end{equation}
Let $\mathcal{E}:=\Ath-\Astar$ denote the error matrix. Since $\dot x_k=\Astar x_k$, the residual of the $k$-th trajectory data is $\Ath x_k-\dot x_k=\mathcal{E}x_k$, and hence $L=\frac1{2N}\sum_k\norm{\mathcal{E}x_k}^2$. Learning thus means driving $\mathcal{E}$ to zero.

The loss does not look at all the entries of $\mathcal{E}$ in the same way. It only sees $\mathcal{E}$ through its action on the directions $x_k$ that appear in the data, and a direction that is never explored cannot be learned. To measure how much each direction is explored, we use the data covariance
\begin{equation}\label{eq:Sigma}
\Sigma:=\frac1N\sum_{k=1}^Nx_kx_k^\top .
\end{equation}
The matrix $\Sigma$ is symmetric and positive semidefinite, since $z^\top\Sigma z=\frac1N\sum_k(x_k^\top z)^2\ge0$ for every vector $z$. If $\Sigma$ is singular, some direction $z\neq0$ is never explored by the data, that is $x_k^\top z=0$ for all $k$. Then $\Ath$ and $\Ath+uz^\top$, for any vector $u$, give the same predictions on all the data, since $(uz^\top)x_k=0$. The data cannot distinguish these two learned models, so the action of $\Astar$ along $z$ cannot be identified. Therefore, in order to avoid missing some modes due to identifiability issues, we assume $\Sigma\succ0$, which means that $X=[x_1,\dots,x_N]$ has full row rank. The rest of the paper shows that $\Sigma$ decides not only whether a direction can be learned, but also how fast.

\section{Learning speeds of the free model}
\label{sec:free}

In this section we show that the covariance $\Sigma$ determines how fast each part of the error is learned when $\Astar$ is free.

\subsection{Loss and data covariance}

Since $\Sigma$ is symmetric and positive semidefinite, it can be written as the eigendecomposition $\Sigma=UPU^\top$, where $U$ is an orthogonal matrix whose columns $u_1,\dots,u_d$ are eigenvectors of $\Sigma$, and $P=\diag(p_1,\dots,p_d)$ contains the eigenvalues $p_j\ge0$. The vectors $u_j$ are the principal directions of the data, and $p_j=\frac1N\sum_k(u_j^\top x_k)^2$ measures how much the data explores the direction $u_j$.

\begin{lem}\label{thm:trace}
The loss \eqref{eq:loss} can be written as
\begin{equation}\label{eq:trace}
L=\half\tr(\mathcal{E}^\top \mathcal{E}\,\Sigma)=\half\sum_{j=1}^dp_j\,\norm{\mathcal{E}u_j}^2 .
\end{equation}
\end{lem}
\begin{pf}
The norm $\norm{\mathcal{E}x_k}^2=\tr(x_k^\top \mathcal{E}^\top \mathcal{E}x_k)$, which is $\tr(\mathcal{E}^\top \mathcal{E}\,x_kx_k^\top)$ by cyclic invariance. Averaging over $k$ yields the first expression of \eqref{eq:trace}. For the second one, we write $\Sigma=\sum_jp_ju_ju_j^\top$ and use
\begin{equation*}
\tr(\mathcal{E}^\top \mathcal{E}\,u_ju_j^\top)=u_j^\top \mathcal{E}^\top \mathcal{E}u_j=\norm{\mathcal{E}u_j}^2 .
\end{equation*}
\hfill$\Box$
\end{pf}

Here $\mathcal{E}u_j$ is the error of the model in the direction $u_j$. The loss is a sum of these errors, each weighted by $p_j$. A strongly explored direction is strongly penalized, and a weakly explored one is weakly penalized.

\subsection{Gradient flow}

Gradient flow, the limit of gradient descent when the step goes to zero, is a standard tool to analyze the training of neural networks. For wide networks, it gives a linear differential equation whose convergence is fastest along the directions with the largest eigenvalues \citep{jacot2018,basri2019}. We use it here to infer a linear model. To train the model, we need the gradient of $L$ with respect to the matrix $\Ath$. It is the matrix $\nabla_{\Ath}L$ such that, for every small change $dA_\theta$ of $A_\theta$, the change of the loss is $dL=\langle\nabla_{A_\theta}L,dA_\theta\rangle$.

\begin{lem}\label{lem:grad}
The gradient of $L$ with respect to $\Ath$ is $\nabla_{\Ath}L=\mathcal{E}\Sigma$.
\end{lem}

\begin{pf}
Since $A_\star$ is fixed, $dE=dA_\theta$. Applying the product rule to the two factors $E^\top$ and $E$ in (\ref{eq:trace}) gives
\begin{equation*}
dL=\tfrac12\tr(dA_\theta^\top E\Sigma)+\tfrac12\tr(E^\top dA_\theta\,\Sigma).
\end{equation*}
The first trace is $\langle E\Sigma,dA_\theta\rangle$. For the second one, cyclic invariance and $\Sigma^\top=\Sigma$ give
\begin{equation*}
\tr(E^\top dA_\theta\,\Sigma)=\tr(\Sigma E^\top dA_\theta)=\tr((E\Sigma)^\top dA_\theta)=\langle E\Sigma,dA_\theta\rangle.
\end{equation*}
Hence $dL=\langle E\Sigma,dA_\theta\rangle$, which means $\nabla_{A_\theta}L=E\Sigma$.
\hfill$\Box$
\end{pf}

The correction applied to $\Ath$ is thus the product of the error $\mathcal{E}$ with the covariance $\Sigma$. Gradient descent with learning rate $\eta>0$ reads $\Ath^{(n+1)}=\Ath^{(n)}-\eta \mathcal{E}^{(n)}\Sigma$, which gives $\mathcal{E}^{(n+1)}=\mathcal{E}^{(n)}(I-\eta\Sigma)$ for the error. To study the convergence speeds, we take $\eta$ to be small. Successive iterates are then close to each other, and they can be seen as points of a curve $\Ath(\tau)$, where $\tau=n\eta$ is the optimization time, not to be confused with the physical time $t$ of the system. The update reads $(\Ath^{(n+1)}-\Ath^{(n)})/\eta=-\mathcal{E}^{(n)}\Sigma$. When $\eta\to0$, the left side is the derivative with respect to $\tau$, which gives the gradient flow
\begin{equation}\label{eq:flow}
\dot{A}_\theta=-\mathcal{E}\Sigma,
\qquad \text{hence} \qquad
\dot{\mathcal{E}}=-\mathcal{E}\Sigma,
\end{equation}
where the dot is the time derivative with respect to $\tau$.

\subsection{Spectral decoupling}

To read the flow direction by direction, we look at the error in the basis of the principal directions, $\widetilde{\mathcal{E}}:=\mathcal{E}U$. Its $j$-th column is $Eu_j$, the error in the direction $u_j$.

\begin{thm}\label{thm:decouple}
In the basis of the principal directions, we can write the error as 
\begin{equation}\label{eq:decouple}
\widetilde{\mathcal{E}}_{ij}(\tau)=\widetilde{\mathcal{E}}_{ij}(0)\,e^{-p_j\tau}.
\end{equation}
Therefore, the principal direction $u_j$ is learned at speed $p_j$.
\end{thm}

\begin{pf}
The solution of the linear differential equation in (\ref{eq:flow}) is of the form $\mathcal{E}(\tau)=\mathcal{E}(0)\,e^{-\Sigma\tau}$.

Since $e^{-\Sigma\tau}=Ue^{-P\tau}U^\top$,
\begin{equation*}
\widetilde{\mathcal{E}}(\tau)=\mathcal{E}(\tau)U=\mathcal{E}(0)Ue^{-P\tau}=\widetilde{\mathcal{E}}(0)\,e^{-P\tau}.
\end{equation*}
A product on the right by the diagonal matrix $e^{-P\tau}$ multiplies the $j$-th column by $e^{-p_j\tau}$, which gives (\ref{eq:decouple}).
\hfill$\Box$
\end{pf}

In the right basis the learning is decoupled, and each direction converges on its own, at the speed $p_j$. The error in the direction $u_j$ is divided by $10$ after a time $\ln(10)/p_j$, so a large $p_j$ means fast learning, a small $p_j$ slow learning, and $p_j=0$ no learning. The same holds for the discrete iterations, with the factor $(1-\eta p_j)^n$ instead of $e^{-p_j\tau}$. The imbalance between the directions is measured by the conditioning
\begin{equation}\label{eq:kappa}
\kappa_{\rm free}=\frac{p_{(1)}}{p_{(d)}},\qquad p_{(1)}\ge p_{(2)}\ge\dots\ge p_{(d)}>0 ,
\end{equation}
the ratio between the fastest and the slowest speeds. The whole error is small only when the slowest direction is learned, which takes a time proportional to $1/p_{(d)}$, whereas the fastest direction needs a time proportional to $1/p_{(1)}$, so a large $\kappa_{\rm free}$ means that the learning is dominated by one slow direction. This is the quantity that the pH structure will modify in Section~\ref{sec:phspeeds}. Before that, we need to understand what the $p_j$ look like for a physical system.

\section{Data covariance and system dynamics}
\label{sec:cov}

The convergence speeds $p_j$ are the eigenvalues of $\Sigma$, but the frequencies of the system are contained in $\Astar$. The frequencies can influence the learning only through the data, along the chain $\Astar\to x(t)\to x_k\to\Sigma$. We now follow this chain.

\subsection{Gramian and Lyapunov equation}

Suppose that the data are made of many trajectories $x(t)=\mathcal{E}^{\Astar t}x_0$ of (\ref{eq:true}), started from random initial states and observed at all times. The sum (\ref{eq:Sigma}) then becomes an average over the initial states and an integral over time.

\begin{assum}\label{ass:init}
$\E[x_0x_0^\top]=I$, so that no direction is privileged at the initial time.
\end{assum}
\begin{assum}\label{ass:hurwitz}
The true matrix $\Astar$ is Hurwitz.
\end{assum}

Under Assumptions~\ref{ass:init} and \ref{ass:hurwitz}, the covariance of the state at time $t$ is \[ \E[x(t)x(t)^\top] = e^{\Astar t}e^{\Astar^\top t}. \] We therefore define \begin{equation} \label{eq:gram} \Sigma := \int_0^\infty e^{\Astar t}e^{\Astar^\top t}\,dt, \end{equation} which is the infinite-horizon controllability Gramian of $\Astar$ corresponding to the input matrix $I$. Since $\Astar$ is Hurwitz, $\Sigma$ is equivalently characterized as the unique positive definite solution of the Lyapunov equation \cite[Sec.~3.8]{zhou1996robust} \begin{equation} \label{eq:lyap} \Astar\Sigma+\Sigma\Astar^\top+I=0.\end{equation}

Equation (\ref{eq:lyap}) gives $\Sigma$ from $\Astar$ without computing the integral. It also lets us study one mode at a time.

\subsection{Damped oscillating modes}

An oscillating mode of $\Astar$ corresponds to a pair of complex conjugate eigenvalues $-\sigma\pm i\omega$, where $\sigma>0$ is the decay rate (the damping) and $\omega$ the frequency. In order to avoid mixed modes, we assume that $\Astar$ is normal, which means it is diagonalizable in an orthonormal basis. Then, in a suitable orthonormal real basis, $\Astar$ is block diagonal, with a $2\times2$ block for each oscillating (complex) mode and a $1\times1$ block $-\sigma$ for each real mode with eigenvalue $-\sigma$. For an oscillating mode the block is
\begin{equation}\label{eq:block}
\mathcal{B}=\begin{pmatrix}-\sigma&\omega\\-\omega&-\sigma\end{pmatrix}=-\sigma I_2+\omega\begin{pmatrix}0&1\\-1&0\end{pmatrix}.
\end{equation}
The first term contracts the plane in all directions (the damping) and the second one makes it rotate (the frequency).

The Lyapunov equation (\ref{eq:lyap}) is then also block diagonal, so the solution $\Sigma$ is block diagonal and each mode can be studied on its own.

\begin{thm}\label{thm:mode}
The covariance $\Sigma_{\rm m}$ of an oscillating mode, which solves $\mathcal{B}\Sigma_{\rm m}+\Sigma_{\rm m}\mathcal{B}^\top+I_2=0$, is
\begin{equation}\label{eq:mode}
\Sigma_{\rm m}=\frac1{2\sigma}\,I_2 .
\end{equation}
It is determined by the damping $\sigma$. For a real eigenvalue $-\sigma$, the covariance is the number $1/(2\sigma)$.
\end{thm}
\begin{pf}
Let $\Sigma_{\rm m}=cI_2$. In $\mathcal{B}+\mathcal{B}^\top$ the terms in $\omega$ cancel, so $\mathcal{B}+\mathcal{B}^\top=-2\sigma I_2$, and the block Lyapunov equation becomes
\begin{equation*}
c\,(\mathcal{B}+\mathcal{B}^\top)+I_2=(1-2\sigma c)\,I_2=0,\qquad\text{that is}\qquad c=\frac1{2\sigma}.
\end{equation*}
\hfill$\Box$
\end{pf}

\begin{cor}\label{cor:speed}
Under Assumptions~\ref{ass:init} and~\ref{ass:hurwitz}, if $\Astar$ is normal, the speeds attached to a mode of decay rate $\sigma$ (two for an oscillating mode and one for a real mode) are equal to
\begin{equation}\label{eq:speed}
p=\frac1{2\sigma}.
\end{equation}
\end{cor}

\begin{pf}
By Theorem~\ref{thm:decouple}, the speeds are the eigenvalues of $\Sigma$, which is block diagonal with one block per mode. For an oscillating mode, the block is $\Sigma_{\rm m}=\frac1{2\sigma}I_2$ by Theorem~\ref{thm:mode}. For a real mode, it is the number $c$ solving $-2\sigma c+1=0$, that is $c=\frac1{2\sigma}$.
\hfill$\Box$
\end{pf}

A lightly damped mode stays visible in the trajectories for a long time and is learned fast. A strongly damped mode disappears quickly from the data and is learned slowly.

\begin{rem}
If $\Astar$ is not normal, the two eigenvalues of $\Sigma_{\rm m}$ are no longer exactly equal, but they remain close when $\Astar$ is close to a normal matrix.
\end{rem}

In summary, in the unconstrained case, a mode is slow to learn when it is strongly damped. We now incorporate the pH structure into the learned model.

\section{The port-Hamiltonian model}
\label{sec:ph}

\subsection{Port-Hamiltonian structure}

We consider a linear pH system without inputs $\dot x=(J-R)Qx$, where $J^\top=-J$, $R^\top=R\succeq0$ and $Q^\top=Q\succ0$. The function $H(x)=\half x^\top Qx$ represents the energy stored in the system. The matrices $J$ and $R$ describe the energy exchanges and dissipation, respectively. To eliminate the non-uniqueness of the pH representation, we consider energy coordinates, in which $Q=I$. Such coordinates can always be obtained through a change of variables.

\begin{assum}\label{ass:ph}
The true matrix can be written as $\Astar=J_\star-R_\star$, with $J_\star^\top=-J_\star$ and $R_\star^\top=R_\star\succeq0$.
\end{assum}

A free matrix $\Ath$ would not keep this structure, since nothing prevents it from creating energy. We therefore build the structure into the model. We learn two free matrices $W_J,W_R\in\R^{d\times d}$ and set
\begin{equation}\label{eq:param}
J_\theta=W_J-W_J^\top,\quad R_\theta=W_RW_R^\top,\quad\Ath=J_\theta-R_\theta .
\end{equation}
By construction, this results in $J_\theta^\top=-J_\theta$ and $R_\theta^\top=R_\theta\succeq0$ which satisfies Assumption~\ref{ass:ph}. The conservative part is linear in $W_J$, whereas the dissipative part is quadratic in $W_R$. We will see that this difference leads to two different learning behaviors.

\subsection{The gradient splits between $J$ and $R$}

Although $\Ath$ is now decomposed into $J_\theta$ and $R_\theta$, the prediction remains $\Ath x$. Consequently, the error $\mathcal{E}$ and the loss retain the same expressions, and by Lemma~\ref{lem:grad} the gradient with respect to $\Ath$ remains $G:=\mathcal{E}\Sigma$.

However, the trainable parameters are $W_J$ and $W_R$, so we need to compute the gradient of $L$ with respect to these matrices. Using the chain rule,  A small change in these parameters introduces a change $d\Ath$, resulting in a change in the loss given by
\begin{equation*}
dL=\inner{G,d\Ath}.
\end{equation*}

\begin{lem}\label{thm:gradph}
The gradients of the loss with respect to the conservative and dissipative parameter matrices are given by
\begin{equation}\label{eq:gradph}
\begin{gathered}
\nabla_{W_J}L=G-G^\top=2\skw(G),\\
\nabla_{W_R}L=-(G+G^\top)W_R=-2\sym(G)\,W_R .
\end{gathered}
\end{equation}
\end{lem}
\begin{pf}
If only $W_J$ varies, $d\Ath=dW_J-dW_J^\top$, so
\begin{equation*}
    dL=\inner{G,dW_J}-\inner{G,dW_J^\top}.
\end{equation*}
Using the transpose property of the trace \citep{hornjohnson2013}, we obtain
\begin{align*}
dL&=\inner{G,dW_J}-\inner{G^\top,dW_J}\\
&=\inner{G-G^\top,dW_J}.
\end{align*}

If only $W_R$ varies, then
\begin{equation*}
d\Ath=-(dW_R\,W_R^\top+W_R\,dW_R^\top).
\end{equation*}
Using the cyclic property of the trace \citep[Appendix~A.2]{laurent2023featurecollapse}, the first term gives
\begin{equation*}
\inner{G,dW_R\,W_R^\top}=\inner{GW_R,dW_R}.
\end{equation*}
Similarly, the second term gives
\begin{equation*}
\inner{G,W_R\,dW_R^\top}=\inner{W_R^\top G,dW_R^\top}=\inner{G^\top W_R,dW_R}.
\end{equation*}
Hence $dL=-\inner{(G+G^\top)W_R,dW_R}$, which completes the proof.
\hfill$\Box$
\end{pf}

This shows that the block $J$ is driven by the skew-symmetric part of $G$ and the block $R$ by its symmetric part. The same gradient $G=\mathcal{E}\Sigma$ is thus shared between two blocks that behave differently. We now study how fast each of them learns.

\section{Learning speeds of the port-Hamiltonian model}
\label{sec:phspeeds}

By Assumption~\ref{ass:ph} and (\ref{eq:param}), $\Ath-\Astar=(J_\theta-J_\star)-(R_\theta-R_\star)$, so the error splits into $\mathcal{E}=\mathcal{E}_J-\mathcal{E}_R$, where $\mathcal{E}_J=J_\theta-J_\star$ is skew-symmetric and $\mathcal{E}_R=R_\theta-R_\star$ is symmetric.

We study how fast each block is learned, starting with $J$.

\subsection{The conservative block}

To isolate the effect of $J$, we set $R_\theta=R_\star$ and train only $W_J$. Then $\mathcal{E}_R=0$ and $\mathcal{E}=\mathcal{E}_J$.

When both blocks are trained, they interact through $\Sigma$, because the symmetric part of $\mathcal{E}_J\Sigma$ also drives $R$ as soon as $p_i\neq p_j$. We leave this interaction aside for future work to be able to derive the following theoretical results.

We write all matrices in the basis of the principal directions, that is we replace $\mathcal{E}_J$ by $U^\top \mathcal{E}_JU$, which is still skew-symmetric. Then $\Sigma=P=\diag(p_1,\dots,p_d)$, and the entry $(i,j)$ of $\mathcal{E}_J$ is the component along $u_i$ of the error in the direction $u_j$.

\begin{thm}\label{thm:Jspeeds}
Along the gradient flow $\dot W_J=-\nabla_{W_J}L$, 
the error of the conservative block satisfies 
$\dot{ \mathcal{E}}_J = -4\skw(\mathcal{E}_J \Sigma)$, and each entry $(i,j)$ with $i<j$ satisfies
\begin{equation}\label{eq:Jspeeds}
(\mathcal{E}_J)_{ij}(\tau)=(\mathcal{E}_J)_{ij}(0)\,e^{-2(p_i+p_j)\tau}.
\end{equation}
It is therefore learned at speed $2(p_i+p_j)$.
\end{thm}
\begin{pf}
By Lemma~\ref{thm:gradph}, $\dot W_J=-2\skw(G)$ is skew-symmetric, so $\dot W_J^\top=-\dot W_J$ and
\begin{equation*}
\dot{ \mathcal{E}}_J=\dot J_\theta=\dot W_J-\dot W_J^\top=2\dot W_J=-4\skw(\mathcal{E}_J\Sigma),
\end{equation*}
where $\dot{\mathcal{E}}_J =\dot J_\theta$ because $J_\star$ is constant.

This equation is written in the original basis. To read it direction by direction, we write it in the basis of the principal directions. Let $U$ be the orthogonal matrix such that $\Sigma=UPU^\top$, with $P=\diag(p_1,\dots,p_d)$. Multiplying the equation by $U^\top$ on the left and by $U$ on the right, and using the identity $\skw(U^\top MU)=U^\top\skw(M)U$, which moves $U$ inside $\skw$, we obtain
\begin{equation*}
\tfrac{d}{d\tau}\big(U^\top\mathcal{E}_JU\big)=-4\,\skw\big(U^\top\mathcal{E}_JU\,P\big).
\end{equation*}
As announced before the theorem, we denote $U^\top\mathcal{E}_JU$ again by $\mathcal{E}_J$, which is still skew-symmetric, so that $\dot{\mathcal{E}}_J=-4\skw(\mathcal{E}_JP)$. Since $P$ is diagonal and $\mathcal{E}_J$ is skew-symmetric,
\begin{equation*}
(\mathcal{E}_JP)_{ij}=(\mathcal{E}_J)_{ij}\,p_j,\qquad(\mathcal{E}_J)_{ji}=-(\mathcal{E}_J)_{ij}.
\end{equation*}
Therefore
\begin{equation*}
\skw(\mathcal{E}_JP)_{ij}=\half\big((\mathcal{E}_J)_{ij}p_j-(\mathcal{E}_J)_{ji}p_i\big)=\half(p_i+p_j)\,(\mathcal{E}_J)_{ij},
\end{equation*}
and
\begin{equation*}
\tfrac{d}{d\tau}(\mathcal{E}_J)_{ij}=-2(p_i+p_j)\,(\mathcal{E}_J)_{ij}.
\end{equation*}
\hfill$\Box$
\end{pf}

In the free model, the direction $u_j$ is learned at the speed $p_j$ (Theorem~\ref{thm:decouple}). Here, a skew-symmetric entry links two directions $u_i$ and $u_j$, and its speed $2(p_i+p_j)$ is the sum of the values that measure how much the data explores them. A weakly explored direction is therefore learned fast as soon as it is linked to a strongly explored one.

The smallest and the largest speeds of the entries are $2(p_{(d-1)}+p_{(d)})$ and $2(p_{(1)}+p_{(2)})$, so the conditioning of the conservative block is
\begin{equation}\label{eq:kappaJ}
\kappa_J=\frac{p_{(1)}+p_{(2)}}{p_{(d-1)}+p_{(d)}} .
\end{equation}
It compares the $d(d-1)/2$ entries of $\mathcal{E}_J$, whereas $\kappa_{\rm free}$ compares the $d$ directions of $\mathcal{E}$.

\providecommand{\dashpot}[3]{
  \pgfmathsetmacro{\xc}{(#1+#2)/2}
  \draw (#1,#3) -- (\xc-0.12,#3);
  \draw (\xc-0.12,#3+0.17) -- (\xc-0.12,#3-0.17);
  \draw (\xc-0.34,#3+0.23) -- (\xc+0.34,#3+0.23) -- (\xc+0.34,#3-0.23) -- (\xc-0.34,#3-0.23);
  \draw (\xc+0.34,#3) -- (#2,#3);}
\providecommand{\resistor}[3]{
  \pgfmathsetmacro{\xc}{(#1+#2)/2}
  \draw (#1,#3) -- (\xc-0.42,#3) (\xc+0.42,#3) -- (#2,#3);
  \draw (\xc-0.42,#3-0.17) rectangle (\xc+0.42,#3+0.17);}
\begin{figure*}[t]
\begin{center}
\resizebox{0.485\textwidth}{!}{%
\begin{tikzpicture}[x=1cm,y=1cm,line width=1pt,line cap=round,
  mass/.style={draw,fill=gray!12,minimum width=1.2cm,minimum height=1.2cm,inner sep=0pt,font=\normalsize},
  spring/.style={decorate,decoration={coil,aspect=0.5,segment length=4pt,amplitude=4pt,pre length=5pt,post length=5pt}},
  lab/.style={font=\normalsize}]
\node[lab] at (-0.5,1.2) {\textbf{(a)}};
\foreach \w/\s in {0/-1,9.4/1}{
  \draw (\w,-3.7) -- (\w,1.1);\foreach \y in {-3.6,-3.4,...,1.0}{\draw[line width=0.5pt] (\w,\y) -- ++(\s*0.14,-0.14);}}
\draw (0,-3.7) -- (9.4,-3.7);\foreach \x in {0.1,0.3,...,9.3}{\draw[line width=0.5pt] (\x,-3.7) -- ++(-0.14,-0.14);}
\foreach \x/\n in {2.15/1,4.85/2,7.25/{10}}{
  \node[mass] at (\x,0) {$m_{\n}$};
  \begin{scope}[shift={(\x,-0.6)},rotate=-90]\dashpot{0}{3.1}{0}\end{scope}
  \node[lab] at (\x+0.5,-2.2) {$\alpha$};}
\foreach \a/\b/\n in {0/1.55/1,2.75/4.25/2,7.85/9.4/{11}}{
  \draw[spring] (\a,0.4) -- (\b,0.4);
  \node[lab] at ({(\a+\b)/2},0.95) {$k_{\n}$};
  \dashpot{\a}{\b}{-0.4}
  \node[lab] at ({(\a+\b)/2},-1.0) {$\beta k_{\n}$};}
\foreach \y in {0.4,-0.4}{\draw (5.45,\y) -- (5.75,\y) (6.35,\y) -- (6.65,\y);}
\node[lab] at (6.05,0) {$\cdots$};
\end{tikzpicture}}\hfill
\resizebox{0.485\textwidth}{!}{%
\begin{tikzpicture}[x=1cm,y=1cm,line width=1pt,line cap=round,
  coil/.style={decorate,decoration={coil,aspect=0.5,segment length=5pt,amplitude=5pt,pre length=5pt,post length=5pt}},
  lab/.style={font=\normalsize}]
\node[lab] at (-0.5,1.2) {\textbf{(b)}};
\draw (0,-3.7) -- (9.4,-3.7);\foreach \x in {0.1,0.3,...,9.3}{\draw[line width=0.5pt] (\x,-3.7) -- ++(-0.14,-0.14);}
\draw (0,0.4) -- (0,-3.7) (9.4,0.4) -- (9.4,-3.7);
\fill (0,-0.4) circle (2.2pt) (9.4,-0.4) circle (2.2pt) (0,-3.7) circle (2.2pt) (9.4,-3.7) circle (2.2pt);
\foreach \a/\b/\n in {0/2.15/1,2.15/4.85/2,7.25/9.4/{11}}{
  \draw[coil] (\a,0.4) -- (\b,0.4);
  \node[lab] at ({(\a+\b)/2},0.95) {$\ell_{\n}$};
  \resistor{\a}{\b}{-0.4}
  \node[lab] at ({(\a+\b)/2},-1.0) {$R_{\n}$};}
\foreach \y in {0.4,-0.4}{\draw (4.85,\y) -- (5.75,\y) (6.35,\y) -- (7.25,\y);}
\node[lab] at (6.05,0) {$\cdots$};
\foreach \x/\n in {2.15/1,4.85/2,7.25/{10}}{
  \draw (\x,0.4) -- (\x,-2.25) (\x,-2.6) -- (\x,-3.7);
  \draw (\x-0.45,-2.25) -- (\x+0.45,-2.25) (\x-0.45,-2.6) -- (\x+0.45,-2.6);
  \fill (\x,0.4) circle (2.2pt) (\x,-0.4) circle (2.2pt) (\x,-1.65) circle (2.2pt) (\x,-3.7) circle (2.2pt) (\x+1.1,-3.7) circle (2.2pt);
  \node[lab,anchor=east] at (\x-0.12,-3.15) {$C_{\n}$};
  \draw (\x,-1.65) -- (\x+1.1,-1.65) -- (\x+1.1,-1.95);
  \draw (\x+1.1-0.17,-1.95) rectangle (\x+1.1+0.17,-3.05);
  \draw (\x+1.1,-3.05) -- (\x+1.1,-3.7);
  \node[lab,anchor=east] at (\x+1.1-0.12,-3.3) {$R_0$};
  \node[lab] at (\x-0.5,0.8) {$v_{\n}$};}
\end{tikzpicture}}
\caption{Test systems: (a) mass-spring-damper chain and (b) RLC ladder.}
\label{fig:systems}
\end{center}
\end{figure*}
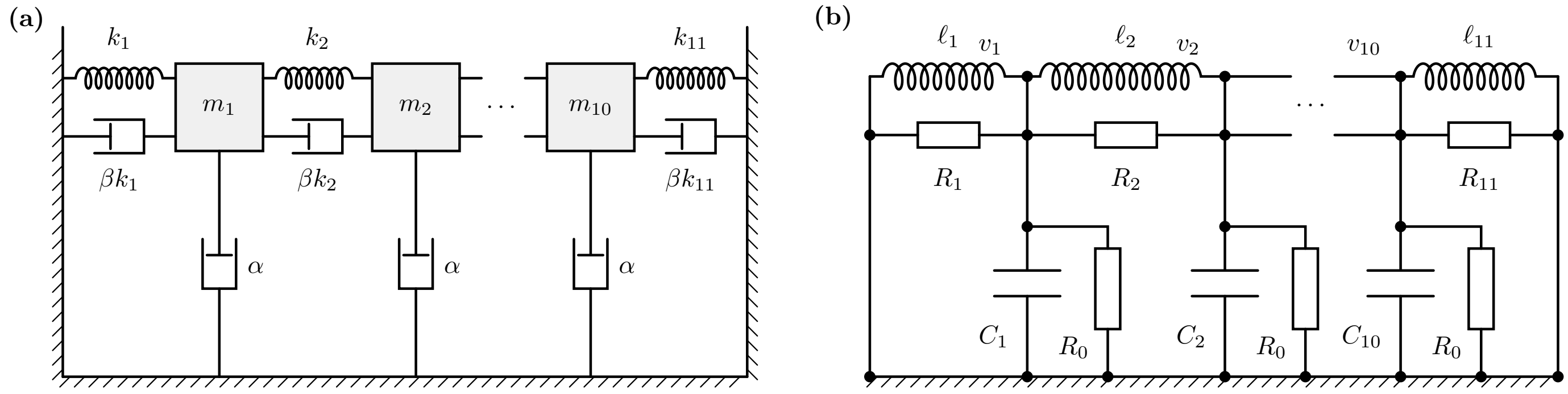

\begin{cor}\label{cor:cond}
Under the assumptions of Theorem~\ref{thm:Jspeeds}, for $d\ge2$ and $p_{(d)}>0$, the conditioning of the conservative part is lower than or equal to that of the free model, that is $\kappa_J\le\kappa_{\rm free}$.
\end{cor}
\begin{pf}
The inequality $\kappa_J\le\kappa_{\rm free}$ reads
\begin{equation*}
\frac{p_{(1)}+p_{(2)}}{p_{(d-1)}+p_{(d)}}\le\frac{p_{(1)}}{p_{(d)}}.
\end{equation*}
Since $p_{(d-1)}+p_{(d)}>0$ and $p_{(d)}>0$, this is equivalent to
\begin{gather*}
(p_{(1)}+p_{(2)})\,p_{(d)}\le p_{(1)}\,(p_{(d-1)}+p_{(d)})\\
\iff p_{(2)}\,p_{(d)}\le p_{(1)}\,p_{(d-1)}.
\end{gather*}
The last inequality holds because $p_{(1)}\ge p_{(2)}\ge0$ and $p_{(d-1)}\ge p_{(d)}\ge0$.
\hfill$\Box$
\end{pf}

Without structure, one weakly explored direction slows down the whole learning, whereas with $J$ each direction is paired with another one, which raises the smallest speed. For example, with $d=2$, $p_1=100$ and $p_2=1$, the free model has $\kappa_{\rm free}=100$, with a slowest speed equal to $p_2=1$. The conservative block has a single entry, learned at speed $2(p_1+p_2)=202$, so that $\kappa_J=1$.

More generally, the gain brought by $J$ depends on how the speeds are arranged. Equation~(\ref{eq:kappaJ}) gives
\begin{equation*}
\frac{\kappa_J}{\kappa_{\rm free}}=\Big(1+\frac{p_{(2)}}{p_{(1)}}\Big)\frac{p_{(d)}}{p_{(d-1)}+p_{(d)}}.
\end{equation*}
The gain is large when the smallest speed is isolated, that is $p_{(d)}\ll p_{(d-1)}$, and $p_{(1)}\approx p_{(2)}$, since then $\kappa_J/\kappa_{\rm free}\approx2p_{(d)}/p_{(d-1)}$.

\subsection{The dissipative block}

The block $R$ behaves differently, because $R_\theta=W_RW_R^\top$ is quadratic in $W_R$. By Lemma~\ref{thm:gradph}, the gradient flow on $W_R$ is
\begin{equation}\label{eq:WRflow}
\dot W_R=2\sym(G)\,W_R .
\end{equation}

In particular, if $W_R=0$ then $\dot W_R=0$. This is a fixed point, so $R_\theta$ can never grow. Thus $W_R$ must be initialized away from zero.

To study the convergence speed of the dissipative block, we consider the simplest setting, where the conservative block has already been learned.

\begin{thm}\label{thm:Rspeeds}
Assume that $J$ has been learned, $\mathcal{E}_J=0$, so that $\mathcal{E}=-\mathcal{E}_R$ and $G=-\mathcal{E}_R\Sigma$. Assume also that, in the basis of the principal directions, $\Sigma=\diag(p_1,\dots,p_d)$ and $R_\star=\diag(r_1,\dots,r_d)$. Then, near convergence, the entry $(i,j)$ of the dissipative error satisfies
\begin{equation}\label{eq:Rspeeds}
(\dot{\mathcal{E}}_R)_{ij}\approx-(p_i+p_j)(r_i+r_j)\,(\mathcal{E}_R)_{ij}.
\end{equation}
It is therefore learned at speed $(p_i+p_j)(r_i+r_j)$.
\end{thm}

\begin{pf}
Since $R_\theta=W_RW_R^\top$ and $R_\star$ is constant, the product rule and (\ref{eq:WRflow}) give
\begin{align*}
\dot{\mathcal{E}}_R=\dot R_\theta&=\dot W_RW_R^\top+W_R\dot W_R^\top\\
&=2\sym(G)R_\theta+2R_\theta\sym(G).
\end{align*}
With $G=-\mathcal{E}_R\Sigma$ and $\Sigma$ diagonal,
\begin{equation*}
\sym(G)_{ij}=-\half(p_i+p_j)\,(\mathcal{E}_R)_{ij}.
\end{equation*}
Near convergence, $R_\theta=R_\star+\mathcal{E}_R$ with $\mathcal{E}_R$ small, and $\sym(G)$ is of the order of $\mathcal{E}_R$, so the products can be computed with $R_\theta\approx R_\star$. Since $R_\star$ is diagonal, $(\sym(G)R_\star)_{ij}=\sym(G)_{ij}\,r_j$ and $(R_\star\sym(G))_{ij}=r_i\,\sym(G)_{ij}$, hence
\begin{equation*}
(\dot{\mathcal{E}}_R)_{ij}\approx2(r_i+r_j)\sym(G)_{ij}=-(p_i+p_j)(r_i+r_j)\,(\mathcal{E}_R)_{ij}.
\end{equation*}
\hfill$\Box$
\end{pf}

The resulting convergence speed is the product of how much the data explores the two directions and of the size of the dissipation in these directions. When $\Astar$ is normal, these two quantities are linked. In the orthonormal basis where $\Astar$ is block diagonal with the blocks (\ref{eq:block}), $R_\star=-\sym(\Astar)$ has the value $\sigma$ on the directions of a mode with decay rate $\sigma$, and $p=1/(2\sigma)$ on the same directions, so that $rp=\half$ for every mode. A strongly damped mode is less explored but more dissipative. These two effects counterbalance each other, ensuring that the speed of the dissipative block does not decrease as the damping increases.

\section{Numerical illustration}
\label{sec:num}

We now illustrate these results on physical systems, from which we measure state data and train the models by gradient descent. We use a mass-spring-damper chain and an RLC ladder, both with Rayleigh damping (Figure~\ref{fig:systems}).

\subsection{Test systems}

\emph{Mass-spring-damper (MSD) chain.} The chain has $n=10$ unit masses linked to their neighbours and to two walls by $11$ springs of stiffnesses $k_j\in\{30,57,84,111,138,165,192,219,246,273,300\}$ N/m, increasing with $j$. The state is $\xi=(q,\dot q)$, where $q\in\R^{10}$ are the positions of the masses and $\dot q$ their velocities. The damping is Rayleigh damping, with a damper $\alpha$ between each mass and the ground and a damper $\beta k_j$ in parallel with each spring, where $\alpha=10^{-3}$ and $\beta=0.05$. The equations of motion are then
\begin{equation*}
\ddot q+D\dot q+Kq=0,\qquad D=\alpha I+\beta K,
\end{equation*}
where $K$ is the tridiagonal stiffness matrix with $K_{ii}=k_i+k_{i+1}$ and $K_{i,i+1}=K_{i+1,i}=-k_{i+1}$. This is a pH system $\dot\xi=(J-R)Q\xi$ with energy $H=\half q^\top Kq+\half\norm{\dot q}^2$ and
\begin{equation*}
J=\begin{pmatrix}0&I\\-I&0\end{pmatrix},\quad R=\begin{pmatrix}0&0\\0&D\end{pmatrix},\quad Q=\begin{pmatrix}K&0\\0&I\end{pmatrix}.
\end{equation*}

\begin{figure*}[t]
\begin{center}
\includegraphics[width=0.92\textwidth]{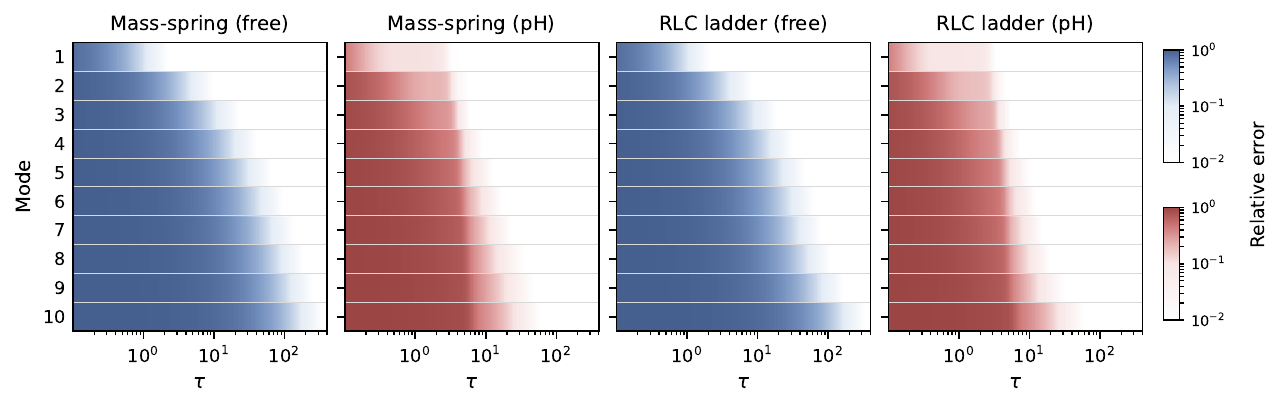}
\caption{Relative error of each mode in function of training time, for the free model and the pH model, on the chain and on the ladder. Each row is a mode, ordered by increasing damping, and the color goes from dark (not learned) to white (learned, error below $1\%$).}
\label{fig:modes}
\end{center}
\end{figure*}

In the energy coordinates $x=Q^{1/2}\xi=(K^{1/2}q,\dot q)$, the system reads
\begin{equation}\label{eq:Astar}
\dot x=\Astar x,\qquad \Astar=J_\star-R_\star,
\end{equation}
with
\begin{equation}\label{eq:chain}
J_\star=\begin{pmatrix}0&G\\-G^\top&0\end{pmatrix},\qquad R_\star=\begin{pmatrix}0&0\\0&D\end{pmatrix},\qquad G=K^{1/2}.
\end{equation}
Since $D$ is a combination of $I$ and $K$, a mode of frequency $\omega_i$, where $\omega_i^2$ is an eigenvalue of $K$, has the decay rate $\sigma_i=\half(\alpha+\beta\omega_i^2)$. Rayleigh damping thus makes the damping grow with the frequency, which spreads the decay rates. The ten decay rates range from $0.24$ to $22.9$, and $\kappa_{\rm free}=169$.

\emph{Resistor-inductor-capacitor (RLC) ladder.} The ladder has $n=10$ nodes, with a capacitor $C=4\,\mu$F between each node and the ground, and $11$ inductors between consecutive nodes, with $\ell_j\in\{0.4,0.76,1.12,1.48,1.84,2.2,2.56,2.92,3.28,3.64,4\}$ mH, increasing with $j$, the first and the last ones being connected to the ground. The Rayleigh damping is given by a resistor $R_0=250\,{\rm k}\Omega$ in parallel with each capacitor and a resistor $R_j=\rho\,\ell_j$ in parallel with each inductor, with $\rho=2.5\cdot10^4\ \Omega/{\rm H}$, so that $R_j$ goes from $10$ to $100\ \Omega$. The state is $\xi=(q_C,\varphi)$, where $q_C\in\R^{10}$ are the charges of the capacitors and $\varphi\in\R^{11}$ the fluxes of the inductors. This is a pH system $\dot\xi=(J-R)Q\xi$ with energy $H=\half C^{-1}\norm{q_C}^2+\half\varphi^\top\ell^{-1}\varphi$ and
\begin{equation*}
J=\begin{pmatrix}0&B\\-B^\top&0\end{pmatrix},\quad R=\begin{pmatrix}D_e&0\\0&0\end{pmatrix},\quad Q=\begin{pmatrix}C^{-1}I&0\\0&\ell^{-1}\end{pmatrix},
\end{equation*}
where $B\in\R^{10\times11}$ has $B_{ii}=1$, $B_{i,i+1}=-1$ and zeros elsewhere, and $D_e$ is the matrix of the conductances of the resistors. We express time in milliseconds, the characteristic time of the circuit, so that both systems have the same time scale. This divides $J_\star$ and $R_\star$ by $1000$ and preserves both the pH structure and $\kappa_{\rm free}$. In the energy coordinates $x=Q^{1/2}\xi$, the system then has the form (\ref{eq:Astar}) with
\begin{equation*}
J_\star=\frac1{1000}\begin{pmatrix}0&G_\ell\\-G_\ell^\top&0\end{pmatrix},\qquad R_\star=\frac1{1000}\begin{pmatrix}D_\ell&0\\0&0\end{pmatrix},
\end{equation*}
with $D_\ell=\tfrac1{R_0C}I+\tfrac1\rho G_\ell G_\ell^\top$, as for the chain, and
\begin{equation*}
G_\ell=\begin{pmatrix}\tfrac1{\sqrt{C\ell_1}}&-\tfrac1{\sqrt{C\ell_2}}&&\\&\ddots&\ddots&\\&&\tfrac1{\sqrt{C\ell_{10}}}&-\tfrac1{\sqrt{C\ell_{11}}}\end{pmatrix}\in\R^{10\times11}.
\end{equation*}
The ladder has one conserved quantity, the sum of the fluxes, so we restrict it to the remaining $20$ states, so that $\Astar$ is Hurwitz. The ten decay rates range from $0.23$ to $23.1$, and $\kappa_{\rm free}=170$, close to the chain.

\subsection{Results}

The data are trajectories started from random initial states with $\E[x_0x_0^\top]=I$ (Assumption~\ref{ass:init}), so that $\Sigma$ is the solution of the Lyapunov equation. Both models are trained by gradient descent from $\Ath=0$, with the step $\eta=10^{-3}$, which approximates the gradient flow, and $\tau=n\eta$ is the optimization time after $n$ iterations. For the pH model, $W_R$ starts from a small random matrix, since $W_R=0$ is a fixed point, and we report the median over five initializations.

Figure~\ref{fig:modes} and Table~\ref{tab:times} show how the error of each mode decreases during training, on the chain and on the ladder. The error matrix is $\mathcal{E}=\Ath-\Astar$, where $\Ath$ is the learned matrix for the free model and $\Ath=J_\theta-R_\theta$ for the pH model. The relative error of mode $i$ is $e_i=\norm{\mathcal{E}V_i}_F/\norm{\Astar V_i}_F$, where the columns of $V_i$ form an orthonormal basis of the invariant subspace of this mode. We number the modes by increasing decay rate $\sigma_i$, and $\tau_i$ is the first time at which $e_i\le1\%$.

\begin{table}[t]
\caption{Time $\tau_i$ at which each mode reaches a $1\%$ error, for the mass-spring-damper chain and the RLC ladder.}
\label{tab:times}
\begin{center}
\footnotesize
\setlength{\tabcolsep}{3.2pt}
\begin{tabular}{r|rrr|rrr}
\hline
 & \multicolumn{3}{c|}{Chain} & \multicolumn{3}{c}{Ladder}\\
$i$ & $\sigma_i$ & free & pH & $\sigma_i$ & free & pH\\
\hline
1 & 0.24 & 2.3 & 4.6 & 0.23 & 2.2 & 3.5\\
2 & 0.94 & 9.6 & 5.4 & 0.83 & 8.4 & 4.8\\
3 & 2.05 & 23 & 5.9 & 1.74 & 19 & 5.4\\
4 & 3.48 & 41 & 8.8 & 2.87 & 32 & 7.4\\
5 & 5.21 & 64 & 12.5 & 4.07 & 47 & 10.1\\
6 & 7.34 & 94 & 17 & 5.23 & 64 & 12.5\\
7 & 9.94 & 134 & 23 & 6.55 & 79 & 14.9\\
8 & 13.2 & 182 & 36 & 8.58 & 108 & 19.4\\
9 & 17.3 & 248 & 47 & 12.5 & 167 & 33\\
10 & 22.9 & 337 & 61 & 23.1 & 337 & 61\\
\hline
$\tau_{10}/\tau_1$ & & 149 & 13 & & 156 & 17\\
\hline
\end{tabular}
\end{center}
\end{table}

\emph{Free model.} On both systems, the modes are learned one after the other, from the least damped to the most damped, and $\tau_i$ increases with $\sigma_i$. This is the spectral bias predicted by Equation~(\ref{eq:speed}). Since the speed of a mode is $p\approx1/(2\sigma)$, with equality when $\Astar$ is normal, the strongly damped modes are the slowest. By the theory, the time needed to learn a mode is inversely proportional to its speed, so that the ratio $\tau_{10}/\tau_1$ between the slowest and the fastest mode should be close to $\kappa_{\rm free}$, the ratio between the largest and the smallest speed. This is what we observe in the experiment:
\begin{itemize}
\item MSD Chain: the last mode is learned at $\tau_{10}=337\approx\ln(100)/p_{\min}$, where $p_{\min}$ is the smallest eigenvalue of $\Sigma$, and $\tau_{10}/\tau_1=149$ with $\kappa_{\rm free}=169$.
\item Ladder: $\tau_{10}=337$ as well, and $\tau_{10}/\tau_1=156$ with $\kappa_{\rm free}=170$.
\end{itemize}

\emph{pH model.} On both systems, the modes are learned in a much narrower window:
\begin{itemize}
\item Chain: $\tau_{10}/\tau_1=13$, against $149$ for the free model.
\item Ladder: $\tau_{10}/\tau_1=17$, against $156$ for the free model.
\end{itemize}
Two effects of Section~\ref{sec:phspeeds} explain this. In the conservative block, each direction is coupled to another one, which raises the smallest speed (Corollary~\ref{cor:cond}). In the dissipative block, the speeds are proportional to $r_i+r_j$ (Theorem~\ref{thm:Rspeeds}), and $r_ip_i\approx\half$, so that a strongly damped mode, which is less explored but more dissipative, is not slow. Thus, the overall time to learn all modes in a satisfactory fashion is much smaller for the structured case, although the least damped mode is learned later than with the free model ($4.6$ against $2.3$ on the chain, $3.5$ against $2.2$ on the ladder), because $W_R$ starts small. A larger initialization removes this delay but slows down the intermediate modes.

\section{Conclusion}

We studied how a linear model is learned by gradient flow, with and without the pH structure. Without structure, the learning speeds are determined by the eigenvalues of the data covariance matrix, which depend on the decay rates of the modes. Consequently, strongly damped modes are learned more slowly. With the pH structure, the conservative part is learned at coupled speeds, improving the conditioning and making the learning times of different modes more uniform.

In future work, we will extend this analysis to architectures based on neural networks, to study the influence of the pH structure on spectral bias in nonlinear system identification.

\bibliography{references}     

\end{document}